\documentclass[a4paper,UKenglish,cleveref, autoref, thm-restate]{lipics-v2021}



\category{} 

\relatedversion{} 

\nolinenumbers 

\usepackage{amsmath}
\usepackage{mathtools}

\usepackage[createShortEnv]{proof-at-the-end}

\usepackage[capitalise]{cleveref}

\usepackage{booktabs}
\usepackage{csquotes}
\usepackage{ulem}
\usepackage{mdframed}
\usepackage{xspace}
\usepackage{fancyvrb}
\usepackage{adjustbox}
\usepackage{relsize}
\usepackage{comment}

\usepackage{mathpartir}
\usepackage{semantic}
\usepackage{stmaryrd}

\usepackage{xparse}
\usepackage{suffix}

\usepackage{pifont}

\newcommand\doubleplus{+\kern-1.3ex+\kern0.8ex}

\newsavebox{\saveboxedarray}

                                        \reservestyle{\command}{\textsf}

\newcommand{\sqube}{\sqsubseteq}

\makeatletter
\DeclareDocumentCommand{\newmathcommand}{ m O{0} m }{%
  \ifcsname\expandafter\@gobble\string#1\space\endcsname
    \expandafter\expandafter\expandafter\let\expandafter\csname old\string#1\expandafter\endcsname\expandafter=\csname\expandafter\@gobble\string#1\space\endcsname
  \else
    \expandafter\let\csname old\string#1\endcsname=#1
  \fi
  \expandafter\newcommand\csname new\string#1\endcsname[#2]{#3}
  \DeclareRobustCommand#1{%
    \ifmmode
      \expandafter\let\expandafter\next\csname new\string#1\endcsname
    \else
      \expandafter\let\expandafter\next\csname old\string#1\endcsname
    \fi
    \next
  }%
}
\makeatother

\newmathcommand{\o}{\circ}

\newcommand{\CatSet}{\mathbf{Set}}

\newcommand{\op}{\textsf{op}}

\newcommand{\Ty}[1]{\mathsf{Ty}({#1})}
 \newcommand\TyG{\Ty{\Gamma}}
 \WithSuffix\newcommand\Ty*[1]{\mathsf{\seq{Ty}}_{#1}}
 \WithSuffix\newcommand\TyG*{\Ty*{\Gamma}}
 \newcommand{\Tm}[1]{\mathsf{Tm}({#1})}
 \newcommand{\TmGT}{\Tm{\Gamma}{T}}
 \WithSuffix\newcommand\Tm*[2]{\mathsf{\seq{Tm}}_{#1,#2}}
 \WithSuffix\newcommand\TmGT*{\Tm*{\Gamma}{\seq{T}}}

\newcommand{\bN}{\mathbb{N}}
\newcommand{\bZero}{\mathbb{0}}
\newcommand{\bOne}{\mathbb{1}}

\newcommand{\bC}{\mathbb{C}}

    \newcommand\blackoline[1]{\colorlet{temp}{.}\color{black}\overline{\color{temp}#1}\color{temp}}
    \newcommand{\seq}[1]{\blackoline{#1}}

\newcommand{\bnfalt}{\mathbf{\,\,\mid\,\,}}
\newcommand{\bnfdef}{\mathbf{\ \Coloneqq\ }}
\newcommand{\bnfadd}{{\mathbf{\ +\!\!\Coloneqq\ }}}
\newcommand{\bnfsub}{{\bf - : : =}}

\newcommand{\ala}{\`a la\xspace}
\newcommand{\MLTT}{Martin-L\"{o}f Type Theory\xspace}

\definecolor{lightgray}{gray}{0.90}

\newcommand{\mynote}[3][red]
    {{\color{#1} \fbox{\bfseries\sffamily\scriptsize#2}
    {\small$\blacktriangleright$\textsf{\emph{#3}}$\blacktriangleleft$}}~}

\newcommand{\je}[1]{\mynote{JE}{#1}}

\newcommand{\typeType}[1]{\mathsf{Type}_{#1}}

\mathlig{||}{\bnfalt}
\mathlig{::=}{\bnfdef}
\mathlig{+::=}{\bnfadd}
\mathlig{-::=}{\bnfsub}
\mathlig{|>}{\vartriangleright}
\mathlig{<|}{\vartriangleleft}
\mathlig{<=}{\Leftarrow}
\mathlig{=>}{\Rightarrow}
\mathlig{>->}{\rightarrowtail}
\mathlig{|->}{\mapsto}
\mathlig{|=>}{\Mapsto}
\mathlig{==}{=}
\mathlig{**}{\times}
\mathlig{<<}{\langle}
\mathlig{>>}{\rangle}
\mathlig{|=}{\vDash}

\usepackage{bbm}
\renewcommand{\mathbb}{\mathbbm}

\newcommand{\citep}{\cite}

\usepackage{amsmath,amscd}
\usepackage{tikz-cd}

\usepackage[frozencache]{minted}

\newminted[agdacode]{agda}{
 ignorelexererrors=true%
}

\newmintinline{agda}{
 ignorelexererrors=true%
}

\newcommand{\agda}[1]{\agdainline{#1}}

\newcommand{\Type}{\typeType{}}

\newcommand{\El}{\mathsf{El}}

\newcommand{\MCC}{\mathcal{C}}
\newcommand{\MCU}{\mathcal{U}}

\renewcommand{\u}{\uparrow}

\newcommand{\codeColumns}[2]{%
  \begin{minipage}{0.5\textwidth}%
    \begin{flalign*}%
      #1%
    \end{flalign*}%
  \end{minipage}%
  \begin{minipage}{0.5\textwidth}%
    \begin{flalign*}%
     #2 %
    \end{flalign*}%
    \end{minipage}%
}%

\usepackage{amsthm}

\makeatletter
\def\cleartheorem#1{%
    \expandafter\let\csname#1\endcsname\relax
    \expandafter\let\csname c@#1\endcsname\relax
}
\makeatother

\usepackage{etoolbox}
\AtBeginEnvironment{definition}{\normalfont}
\AtBeginEnvironment{theorem}{\normalfont}

\renewcommand{\je}[1]{}

\DeclareMathAlphabet{\mathpzc}{OT1}{pzc}{m}{it}

\DeclareUnicodeCharacter{00AC}{\ensuremath{\neg}}                     
\DeclareUnicodeCharacter{00B1}{\ensuremath{\pm}}                      
\DeclareUnicodeCharacter{00B2}{\ensuremath{^2}}                       
\DeclareUnicodeCharacter{00B3}{\ensuremath{^3}}                       
\DeclareUnicodeCharacter{00B7}{\ensuremath{\cdot}}                    
\DeclareUnicodeCharacter{00B9}{\ensuremath{^1}}                       
\DeclareUnicodeCharacter{00D7}{\ensuremath{\times}}                   
\DeclareUnicodeCharacter{02B0}{\ensuremath{^h}}                       
\DeclareUnicodeCharacter{02B3}{\ensuremath{^r}}                       
\DeclareUnicodeCharacter{02E2}{\ensuremath{^s}}                       
\DeclareUnicodeCharacter{0302}{\ensuremath{\hat{\phantom{x}}}}        
\DeclareUnicodeCharacter{0308}{\ensuremath{\ddot{\phantom{x}}}}       
\DeclareUnicodeCharacter{0332}{\ensuremath{\underline{\phantom{x}}}}  
\DeclareUnicodeCharacter{0393}{\ensuremath{\Gamma}}                   
\DeclareUnicodeCharacter{0394}{\ensuremath{\Delta}}                   
\DeclareUnicodeCharacter{0398}{\ensuremath{\Theta}}                   
\DeclareUnicodeCharacter{039B}{\ensuremath{\Lambda}}                  
\DeclareUnicodeCharacter{039E}{\ensuremath{\Xi}}                      
\DeclareUnicodeCharacter{03A0}{\ensuremath{\Pi}}                      
\DeclareUnicodeCharacter{03A3}{\ensuremath{\Sigma}}                   

\DeclareUnicodeCharacter{03A4}{\ensuremath{\mathrm{T}}}  

\DeclareUnicodeCharacter{03A5}{\ensuremath{\Upsilon}}   
\DeclareUnicodeCharacter{03A6}{\ensuremath{\Phi}}       
\DeclareUnicodeCharacter{03A8}{\ensuremath{\Psi}}       
\DeclareUnicodeCharacter{03A9}{\ensuremath{\Omega}}     
\DeclareUnicodeCharacter{03B1}{\ensuremath{\alpha}}     
\DeclareUnicodeCharacter{03B2}{\ensuremath{\beta}}      
\DeclareUnicodeCharacter{03B3}{\ensuremath{\gamma}}     
\DeclareUnicodeCharacter{03B4}{\ensuremath{\delta}}     
\DeclareUnicodeCharacter{03B5}{\ensuremath{\epsilon}}   
\DeclareUnicodeCharacter{03B6}{\ensuremath{\zeta}}      
\DeclareUnicodeCharacter{03B7}{\ensuremath{\eta}}       
\DeclareUnicodeCharacter{03B8}{\ensuremath{\theta}}     
\DeclareUnicodeCharacter{03B9}{\ensuremath{\iota}}      
\DeclareUnicodeCharacter{03BA}{\ensuremath{\kappa}}     
\DeclareUnicodeCharacter{03BB}{\ensuremath{\lambda}}    
\DeclareUnicodeCharacter{03BC}{\ensuremath{\mu}}        
\DeclareUnicodeCharacter{03BD}{\ensuremath{\nu}}        
\DeclareUnicodeCharacter{03BE}{\ensuremath{\xi}}        
\DeclareUnicodeCharacter{03C0}{\ensuremath{\pi}}        
\DeclareUnicodeCharacter{03C1}{\ensuremath{\rho}}       
\DeclareUnicodeCharacter{03C2}{\ensuremath{\varsigma}}  
\DeclareUnicodeCharacter{03C3}{\ensuremath{\sigma}}     
\DeclareUnicodeCharacter{03C4}{\ensuremath{\tau}}       
\DeclareUnicodeCharacter{03C5}{\ensuremath{\upsilon}}   
\DeclareUnicodeCharacter{03C6}{\ensuremath{\varphi}}    
\DeclareUnicodeCharacter{03C7}{\ensuremath{\chi}}       
\DeclareUnicodeCharacter{03C8}{\ensuremath{\psi}}       
\DeclareUnicodeCharacter{03C9}{\ensuremath{\omega}}     
\DeclareUnicodeCharacter{03D1}{\ensuremath{\vartheta}}  

\DeclareUnicodeCharacter{041F}{\ensuremath{\mathrm{PDF\;TODO}}}  
\DeclareUnicodeCharacter{0432}{\ensuremath{\mathrm{PDF\;TODO}}}  
\DeclareUnicodeCharacter{0435}{\ensuremath{\mathrm{PDF\;TODO}}}  
\DeclareUnicodeCharacter{0438}{\ensuremath{\mathrm{PDF\;TODO}}}  
\DeclareUnicodeCharacter{043C}{\ensuremath{\mathrm{PDF\;TODO}}}  
\DeclareUnicodeCharacter{0440}{\ensuremath{\mathrm{PDF\;TODO}}}  
\DeclareUnicodeCharacter{0442}{\ensuremath{\mathrm{PDF\;TODO}}}  
\DeclareUnicodeCharacter{0BA8}{\ensuremath{\mathrm{PDF\;TODO}}}  
\DeclareUnicodeCharacter{0BBF}{\ensuremath{\mathrm{PDF\;TODO}}}  
\DeclareUnicodeCharacter{1100}{\ensuremath{\mathrm{PDF\;TODO}}}  
\DeclareUnicodeCharacter{11F9}{\ensuremath{\mathrm{PDF\;TODO}}}  

\DeclareUnicodeCharacter{1D47}{\ensuremath{^b}}  
\DeclareUnicodeCharacter{1D48}{\ensuremath{^d}}  
\DeclareUnicodeCharacter{1D50}{\ensuremath{^m}}  
\DeclareUnicodeCharacter{1D56}{\ensuremath{^p}}  
\DeclareUnicodeCharacter{1D62}{\ensuremath{_i}}  
\DeclareUnicodeCharacter{1D63}{\ensuremath{_r}}  
\DeclareUnicodeCharacter{1D64}{\ensuremath{_u}}  
\DeclareUnicodeCharacter{1D9C}{\ensuremath{^c}}  

\DeclareUnicodeCharacter{2032}{\ensuremath{\text{\textasciiacute}}}  

\DeclareUnicodeCharacter{2070}{\ensuremath{^0}}  
\DeclareUnicodeCharacter{2074}{\ensuremath{^4}}  
\DeclareUnicodeCharacter{2075}{\ensuremath{^5}}  
\DeclareUnicodeCharacter{2076}{\ensuremath{^6}}  
\DeclareUnicodeCharacter{2077}{\ensuremath{^7}}  
\DeclareUnicodeCharacter{2078}{\ensuremath{^8}}  
\DeclareUnicodeCharacter{2079}{\ensuremath{^9}}  
\DeclareUnicodeCharacter{207A}{\ensuremath{^+}}  
\DeclareUnicodeCharacter{207B}{\ensuremath{^-}}  
\DeclareUnicodeCharacter{207F}{\ensuremath{^n}}  
\DeclareUnicodeCharacter{2080}{\ensuremath{_0}}  
\DeclareUnicodeCharacter{2081}{\ensuremath{_1}}  
\DeclareUnicodeCharacter{2082}{\ensuremath{_2}}  
\DeclareUnicodeCharacter{2083}{\ensuremath{_3}}  
\DeclareUnicodeCharacter{2084}{\ensuremath{_4}}  
\DeclareUnicodeCharacter{2085}{\ensuremath{_5}}  
\DeclareUnicodeCharacter{2086}{\ensuremath{_6}}  
\DeclareUnicodeCharacter{2087}{\ensuremath{_7}}  
\DeclareUnicodeCharacter{2088}{\ensuremath{_8}}  
\DeclareUnicodeCharacter{2089}{\ensuremath{_9}}  
\DeclareUnicodeCharacter{208A}{\ensuremath{_+}}  
\DeclareUnicodeCharacter{208B}{\ensuremath{_-}}  
\DeclareUnicodeCharacter{2091}{\ensuremath{_e}}  
\DeclareUnicodeCharacter{2095}{\ensuremath{_h}}  
\DeclareUnicodeCharacter{2096}{\ensuremath{_k}}  
\DeclareUnicodeCharacter{2097}{\ensuremath{_l}}  
\DeclareUnicodeCharacter{2098}{\ensuremath{_m}}  
\DeclareUnicodeCharacter{2099}{\ensuremath{_n}}  
\DeclareUnicodeCharacter{209A}{\ensuremath{_p}}  
\DeclareUnicodeCharacter{209B}{\ensuremath{_s}}  
\DeclareUnicodeCharacter{209C}{\ensuremath{_t}}  

\DeclareUnicodeCharacter{2102}{\ensuremath{\mathbb{C}}}  
\DeclareUnicodeCharacter{2113}{\ensuremath{\mathpzc{l}}} 

\DeclareUnicodeCharacter{2115}{\ensuremath{\mathbbm{N}}}  
\DeclareUnicodeCharacter{211A}{\ensuremath{\mathbbm{Q}}}  
\DeclareUnicodeCharacter{211D}{\ensuremath{\mathbbm{R}}}  
\DeclareUnicodeCharacter{2124}{\ensuremath{\mathbbm{Z}}}  

\DeclareUnicodeCharacter{2135}{\ensuremath{\aleph}}           
\DeclareUnicodeCharacter{2190}{\ensuremath{\leftarrow}}       
\DeclareUnicodeCharacter{2192}{\ensuremath{\rightarrow}}      
\DeclareUnicodeCharacter{2194}{\ensuremath{\leftrightarrow}}  
\DeclareUnicodeCharacter{219D}{\ensuremath{\leadsto}}         

\DeclareUnicodeCharacter{21A0}{\ensuremath{\twoheadrightarrow}}  

\DeclareUnicodeCharacter{21A6}{\ensuremath{\mapsto}}  

\DeclareUnicodeCharacter{21BE}{\ensuremath{\restriction}}  

\DeclareUnicodeCharacter{21D0}{\ensuremath{\Leftarrow}}       
\DeclareUnicodeCharacter{21D2}{\ensuremath{\Rightarrow}}      
\DeclareUnicodeCharacter{21D4}{\ensuremath{\Leftrightarrow}}  

\DeclareUnicodeCharacter{2200}{\ensuremath{\forall}}      
\DeclareUnicodeCharacter{2203}{\ensuremath{\exists}}      
\DeclareUnicodeCharacter{2204}{\ensuremath{\not\exists}}  
\DeclareUnicodeCharacter{2205}{\ensuremath{\emptyset}}    
\DeclareUnicodeCharacter{2208}{\ensuremath{\in}}          
\DeclareUnicodeCharacter{2209}{\ensuremath{\not\in}}      
\DeclareUnicodeCharacter{220B}{\ensuremath{\ni}}          
\DeclareUnicodeCharacter{220C}{\ensuremath{\not\ni}}      

\DeclareUnicodeCharacter{220E}{{\tiny \ensuremath{\blacksquare}}} 

\DeclareUnicodeCharacter{220F}{{\tiny \ensuremath{\prod}}}  
\DeclareUnicodeCharacter{2211}{\ensuremath{\sum}}           
\DeclareUnicodeCharacter{2218}{\ensuremath{\circ}}          
\DeclareUnicodeCharacter{2219}{\ensuremath{\bullet}}        
\DeclareUnicodeCharacter{221E}{\ensuremath{\infty}}         
\DeclareUnicodeCharacter{2223}{\ensuremath{\mid}}           
\DeclareUnicodeCharacter{2225}{\ensuremath{\parallel}}      
\DeclareUnicodeCharacter{2227}{\ensuremath{\wedge}}         
\DeclareUnicodeCharacter{2228}{\ensuremath{\vee}}           
\DeclareUnicodeCharacter{2229}{\ensuremath{\cap}}           
\DeclareUnicodeCharacter{222A}{\ensuremath{\cup}}           
\DeclareUnicodeCharacter{222B}{\ensuremath{\int}}           
\DeclareUnicodeCharacter{2234}{\ensuremath{\therefore}}     

\DeclareUnicodeCharacter{2237}{\ensuremath{\dblcolon}} 

\newcommand{\dotminus}{\mathop{\mbox{$-^{\hspace{-.5em}\cdot}\,$}}}
\DeclareUnicodeCharacter{2238}{\ensuremath{\dotminus}}  

\DeclareUnicodeCharacter{223C}{\ensuremath{\sim}}       
\DeclareUnicodeCharacter{2243}{\ensuremath{\simeq}}     
\DeclareUnicodeCharacter{2245}{\ensuremath{\cong}}      
\DeclareUnicodeCharacter{2248}{\ensuremath{\approx}}    
\DeclareUnicodeCharacter{2250}{\ensuremath{\doteq}}     

\DeclareUnicodeCharacter{2254}{\ensuremath{\coloneqq}}  

\newcommand{\eqq}{\stackrel{\text{\tiny ?}}{=}}
\DeclareUnicodeCharacter{225F}{\ensuremath{\eqq}}  

\DeclareUnicodeCharacter{2260}{\ensuremath{\neq}}         
\DeclareUnicodeCharacter{2261}{\ensuremath{\equiv}}       
\DeclareUnicodeCharacter{2262}{\ensuremath{\not\equiv}}   
\DeclareUnicodeCharacter{2264}{\ensuremath{\le}}          
\DeclareUnicodeCharacter{2265}{\ensuremath{\ge}}          
\DeclareUnicodeCharacter{226E}{\ensuremath{\nless}}       
\DeclareUnicodeCharacter{226F}{\ensuremath{\ngtr}}        
\DeclareUnicodeCharacter{2270}{\ensuremath{\nleq}}        
\DeclareUnicodeCharacter{2271}{\ensuremath{\ngeq}}        
\DeclareUnicodeCharacter{227A}{\ensuremath{\prec}}        
\DeclareUnicodeCharacter{227C}{\ensuremath{\preceq}}      
\DeclareUnicodeCharacter{2282}{\ensuremath{\subset}}      
\DeclareUnicodeCharacter{2284}{\ensuremath{\not\subset}} 
\DeclareUnicodeCharacter{2283}{\ensuremath{\supset}}      
\DeclareUnicodeCharacter{2286}{\ensuremath{\subseteq}}    
\DeclareUnicodeCharacter{228E}{\ensuremath{\uplus}}       
\DeclareUnicodeCharacter{2291}{\ensuremath{\sqsubseteq}}  
\DeclareUnicodeCharacter{2293}{\ensuremath{\sqcap}}       
\DeclareUnicodeCharacter{2294}{\ensuremath{\sqcup}}       
\DeclareUnicodeCharacter{2295}{\ensuremath{\oplus}}       
\DeclareUnicodeCharacter{22A2}{\ensuremath{\vdash}}       
\DeclareUnicodeCharacter{22A4}{\ensuremath{\top}}         
\DeclareUnicodeCharacter{22A5}{\ensuremath{\bot}}         
\DeclareUnicodeCharacter{22C0}{\ensuremath{\bigwedge}}    
\DeclareUnicodeCharacter{22C2}{\ensuremath{\bigcap}}      
\DeclareUnicodeCharacter{22C3}{\ensuremath{\bigcup}}      
\DeclareUnicodeCharacter{22EE}{\ensuremath{\vdots}}       
\DeclareUnicodeCharacter{22EF}{\ensuremath{\cdots}}       

\DeclareUnicodeCharacter{22F0}{\ensuremath{\iddots}} 

\DeclareUnicodeCharacter{230A}{\ensuremath{\lfloor}}  
\DeclareUnicodeCharacter{230B}{\ensuremath{\rfloor}}  
\DeclareUnicodeCharacter{2308}{\ensuremath{\lceil}}   
\DeclareUnicodeCharacter{2309}{\ensuremath{\rceil}}   
\DeclareUnicodeCharacter{2329}{\ensuremath{\langle}}  
\DeclareUnicodeCharacter{232A}{\ensuremath{\rangle}}  

\DeclareUnicodeCharacter{23CE}{\ensuremath{\Return}}  

\DeclareUnicodeCharacter{2460}{\ensuremath{\text{\ding{172}}}} 
\DeclareUnicodeCharacter{2461}{\ensuremath{\text{\ding{173}}}} 
\DeclareUnicodeCharacter{2462}{\ensuremath{\text{\ding{174}}}} 
\DeclareUnicodeCharacter{2463}{\ensuremath{\text{\ding{175}}}} 
\DeclareUnicodeCharacter{2464}{\ensuremath{\text{\ding{176}}}} 
\DeclareUnicodeCharacter{2465}{\ensuremath{\text{\ding{177}}}} 
\DeclareUnicodeCharacter{2466}{\ensuremath{\text{\ding{178}}}} 
\DeclareUnicodeCharacter{2467}{\ensuremath{\text{\ding{179}}}} 
\DeclareUnicodeCharacter{2468}{\ensuremath{\text{\ding{180}}}} 

\DeclareUnicodeCharacter{25A1}{\ensuremath{\Box}}           
\DeclareUnicodeCharacter{25C5}{\ensuremath{\triangleleft}}  

\DeclareUnicodeCharacter{2660}{\ensuremath{\spadesuit}} 
\DeclareUnicodeCharacter{266D}{\ensuremath{\flat}}      
\DeclareUnicodeCharacter{266F}{\ensuremath{\sharp}}     

\DeclareUnicodeCharacter{2713}{\ensuremath{\checkmark}}  

\DeclareUnicodeCharacter{27E6}{\ensuremath{\llbracket}}  
\DeclareUnicodeCharacter{27E7}{\ensuremath{\rrbracket}}  

\DeclareUnicodeCharacter{27E8}{\ensuremath{\langle}}          
\DeclareUnicodeCharacter{27E9}{\ensuremath{\rangle}}          
\DeclareUnicodeCharacter{27F6}{\ensuremath{\longrightarrow}}  

\DeclareUnicodeCharacter{2983}{\ensuremath{\mathrm{PDF\;TODO}}}  
\DeclareUnicodeCharacter{2984}{\ensuremath{\mathrm{PDF\;TODO}}}  
\DeclareUnicodeCharacter{2985}{\ensuremath{\mathrm{PDF\;TODO}}}  
\DeclareUnicodeCharacter{2986}{\ensuremath{\mathrm{PDF\;TODO}}}  

\DeclareUnicodeCharacter{2987}{\ensuremath{\llparenthesis}}  
\DeclareUnicodeCharacter{2988}{\ensuremath{\rrparenthesis}}  

\DeclareUnicodeCharacter{29F5}{\ensuremath{\setminus}}   

\DeclareUnicodeCharacter{2A06}{\ensuremath{\bigsqcup}} 
\DeclareUnicodeCharacter{2C7C}{\ensuremath{_j}}       

\DeclareUnicodeCharacter{D7B0}{\ensuremath{\mathrm{PDF\;TODO}}} 

\DeclareUnicodeCharacter{1D7D9}{\ensuremath{\mathbbm{1}}}  

\title{Expanding Universes \ala Tarski}
\subtitle{DRAFT Version}

\author{Joseph Eremondi}{University of Regina}{}{}{}

\authorrunning{DRAFT} 

\Copyright{Joseph Eremondi} 

\begin{document}

\maketitle



\section{Introduction}
\label{sec:intro}

This work examines the problem of modelling type theory in type theory,
in a way that is extensible, and how one can go about proving that a universe of types
has certain algebraic structures.

In doing so, we break the problem into three the following parts:
\begin{enumerate}
  \item Using category theory to express generic sufficient criteria for when well-founded induction can be used to show an object has some algebraic structure
  \item Using descriptions of inductive recursive datatypes to make a sized notion of Universe \ala Tarski, and showing that this makes it a candidate for the generic construction in (1)
\end{enumerate}
\subsection{Type Theory in Type Theory and Universes \ala Tarski}

Being able to model dependent type theories using proof assistants,
which are themselves based on dependent type theory,
has been long sought after.
Several advances have been made, such as using generic programming~\citep{mcbrideOutrageousMeaningfulCoincidences2010} quotient inductive types~\citep{kaposiTypeTheoryType},
mechanized logical relations~\citep{abelDecidabilityConversionType2017}, and axiomatic models of set theory~\citep{sozeauCoqCoqCorrect2019}.
\je{TODO coq in coq}
Being able to model type theory in itself gives increased confidence in the metatheory of new systems,
while allowing for the compiler to assist with managing complex details, as well as automating tedious proofs.

However, the existing presentations of type theory in type theory are unable to combine two aspects: extensibility
and introspection. The existing strategies fall mainly into two broad categories: those with open universes, and those with closed universes.
\begin{itemize}
  \item \textbf{Open Universe.} These are denotational models where one chooses a domain, and shows that it is closed under operations corresponding to the
        main type and term formers of a theory. This approach supports extensibility: the domain is typically large, so adding
        new type formers or features to the theory of interest amounts to showing that certain operations exist in the domain.
        However, they do not allow for type introspection: the openness of the model means there is no way to exhaustively ``pattern match'' on the collection of types.
        For example, in a set theoretic model, if each type corresponds to a set, no finite set of cases will cover all the sets, unless there is a catch-all case with nearly
        no information
        about the set of interest.

  \item \textbf{Closed Universe.} Here, the allowed types correspond to a finite set of formers, both in the original type theory and in the model.
        Usually in these models, inductive-recursive types are used to mutually define a datatype of codes and an interpretation of those codes into (meta) types.
        Since there are finitely many constructors for codes, pattern matching is allowed, making them ideal for modelling type-case or other operations
        that are defined on the syntax of types.
        However, closed universes are not extensible: proofs tend to be monolithic inductions and adding a type former requires updating each
        part of the model that pattern matches on codes, likely in multiple files or disparate parts.
\end{itemize}

For many type theories, the lack of introspection is not an issue.
However, the ability to define operations by cases on types is crucial for some areas,
such as exceptional type theory~\citep{pedrotReasonablyExceptionalType2019}, gradual type theory~\citep{lennon-bertrandGradualizingCalculusInductive2022},
observational type theory~\citep{altenkirchObservationalEqualityNow2007}, 
metaprogramming~\citep{sozeauMetaCoqProject2020},
and formal modelling of typeclasses~\citep{sozeauFirstClassTypeClasses2008}.

This work focuses on how to make a closed but extensible universe,
and specifically how to combine proofs about the parts into a proof about the whole
for cases that are too complex for the usual proofs by induction.

\subsubsection{An Example Universe}
\label{subsec:exampleUni}
As a running example, we will use the following universe \ala Tarski:

\codeColumns{
    &\mathsf{data}\ \bC : \Type\ \mathsf{where}\\
    &\qquad Unit : \bC \\
    &\qquad Nat : \bC \\
    &\qquad Pi : (x : \bC) -> (\El\ x -> \bC) -> \bC \\
    &\qquad Vec : \bC -> \El\ Nat -> \bC \\
}{
  &\El : \bC -> \Type\\
  &\El\ Unit = \bOne \\
  &\El\ Nat = \bN \\
  &\El\ (Pi\ d\ c) = (x : \El\ d)\to(c\ x)\\
  &\El\ (Vec\ A\ 0) = \bOne\\
  &\El\ (Vec\ A\ (S\ n)) = \El\ A \times \El\ (Vec\ A\ n)
}

We use the name $\bC$ as an abbreviation for ``Code.''
The formers $Unit$, $Nat$, $Vec$ and $Pi$ are just constructors of the datatype $\bC$,
and are distinct from their actual interpretations as types in the metatheory.
\je{TODO better word}
Here $\bOne$ and $\bN$ refer to the ordinary unit and Peano natural number types
in the host type theory.

Describing a type theory this way gives allows for an intrinsically typed representation
using higher-order abstract syntax (HOAS). We can represent any term from syntactic \MLTT
with unit, numbers, functions, and vectors, by representing syntactic variables with actual
$\lambda$-bound variables in the meta-language.
Moreover, because $\bC$ is an inductive type, we can pattern match on codes,
without having to account for all possible meta types.

For example, if we wanted to enable a type theory with implicit conversions between
unit and zero-length vectors, we could write the following functions:

\codeColumns{
 & UnitLike : \bC -> Type\\
 & UnitLike\ Unit = \bOne \\
 & UnitLike\ (Vec\ \_\ 0) = \bOne \\
 & UnitLike\ \_ = \bZero
}{
  & cast : \forall (c : \bC) -> UnitLike\ c -> \El\ Unit -> \El\ c\\
  & cast\ Unit \_ x = x\\
  & cast\ (Vec\ \_\ 0) \_ x = x\\
  &\texttt{-- other cases unnecessary, False in scope}
}

We could then prove that, for example, $cast$ is an isomorphism for each $c$,
or that using the dependent eliminator for $Unit$ is permissible on empty vectors in the model.

\subsection{Descriptions and Generic Programming}

One solution to the problem of building an extensible but introspectible universe is
to use  descriptions of datatypes.
Instead of defining a monolithic (meta) type of codes for object types, one describes
each type former as a functor, then takes the fixed-point of their sum.
This approach brings the encoding/decoding of a Universe \ala Tarski one universe higher:
to ensure strict positivity, the way of specifying a functor via a special type of codes,
called descriptions, which are interpreted into an inductive recursive type~
\je{dybjerFiniteAxiomatizationInductiverecursive1999,ghaniVariationsInductiveRecursiveDefinitions2017}.

\subsection{The Expression Problem }
From a proof power point of view, building a Universe \ala Tarski
this way is sufficient for many models.
However, from a proof engineering point of view, this technique has major deficiencies,
which are essentially a manifestation of the expression problem~\citep{wadlerExpressionProblem,reynoldsUserDefinedTypesProcedural1978}.

\textbf{Locality:} to prove anything about $\bC$ and its interpretation,
one must pattern
  match on values of type $\bC$.
  In a set- or domain-theoretic, one can look at the interpretation of $\Pi$-types and show that they have the desired properties, then look at $\mathsf{Nat}$, etc.
  With the Tarski approach, however, one must write monolithic proof which handles each
  type former.
  Deriving induction principles using tactics is a possible solution,
  but the main tactic-based provers (Lean and Rocq) do not support inductive-recursive types,
  while Agda supports induction-recursion but has a very shallow pool of tactics and metaprograms.

  \textbf{Extensibility:} As a result of the requirement to write monolithic proofs,
  any time one adds a type former to the type of codes, they must visit pattern matches on $\bC$
  and add new cases for the new constructors. Such matches may be distributed throughout a code base. Moreover, it prohibits (or at least complicates) proofs which are generic in the number or form of type formers.
  For example, most dependently typed languages allow programmers to write
  their own inductive types,
  where all defined types are (definitionally) distinct,
  even if they are structurally identical.
  The Tarski approach makes it difficult to model such languages where the exact set of
  types may vary from program to program.

\subsection{Datatype Generic Programs and Proofs}

  The solution to allowing extensible universes is another, slightly more complex, universe.
  Datatype-gemeric programs and proofs can be parameterized by \textit{descriptions}
  of datatypes~\citep{mcbrideOrnamentalAlgebrasAlgebraic2011,chapmanGentleArtLevitation2010} which are then interpreted to an inductive type.
  Specifically, each description can be interpreted to functor for which a fixed point exists.
  Extending datatype-generic programming to inductive-recursive types is well-studied~\citep{dybjerFiniteAxiomatizationInductiverecursive1999,ghaniVariationsInductiveRecursiveDefinitions2017}.
  Instead of just a type functor, each
  description is interpreted to a mapping
  $\Sigma(X : \Type)\ldotp(X -> \Type) -> \Sigma (X_F : \Type)\ldotp (X_F -> \Type)$,
  e.g., as an endofunctor on universes.

  Descriptions show promise for allowing local, extensible models of type theory:
  one can separately model each functor $F_{i}(X)$,
  then build the whole universe as $\mu X \ldotp \coprod_i F_i(X)$.
  Writing each functor as the interpretation of a description ensures that its initial algebra,
  and hence its fixed-point, exists.
  \je{TODO a bit more complicated than this}

  For instance, in our $\bC$ example above, we can make functors:
  \begin{itemize}
    \item $F_1(X, \El_X) = (\bOne, \bOne)$,
    \item $F_2(X, \El_X) = (\bOne, \bN)$
    \item $F_3(X, \El_X) = \Sigma(dom : X)\ldotp (\El_X\ dom -> X)$
    \item $F_4(X, \El_X) = X \times \bN$
  \end{itemize}

  Then $\bC$ can be interpreted as the fixed point of $\coprod_{1 \ldots 4} F_i$.

  Moreover, initiality allows us to write some proofs modularly for $\bC$.
  \je{TODO: expand on this, need to figure what the dependent eliminator looks like from initiality}.
  Suppose we are trying to show a property $\forall (x : \bC)\ldotp P(x)$.
  We can, separately, for each $F_i$, show that $P(x) \implies P(\mathsf{inj_i}\ x)$,
  then use initiality (i.e. the induction principle for $\bC$)
  to combine these separate proofs and show that this holds for all $x : \bC$.

\subsection{Challenge: Forming Algebraic Structures}

Unfortunately, this technique does not scale to properties that are not of the form $\forall x \ldotp P(x)$.
For example, we may want to augment $\bC$ with $\top$ and $\bot$ values and build a semilattice structure on $\bC$, where the ordering $\sqube$ and the meet $\sqcap$
are defined recursively. However, the eliminator for the inductive type only gives a way to build functions that consume
a single $\bC$ value.
Likewise, a proof of transitivity of $\sqube$ will need to recur on three different inputs.
Moreover, in an inductively defined algebraic structure, the proofs of various properties may be mutually recursive:
the proof of transitivity of $\sqube$ for $x, y, and z$ may require knowledge that $\sqcap$ is monotone for smaller values.
\je{TODO more believable example?}

In essence, the problem is that we don't want to do induction in particular elements, but rather, we want
to inductively show a property holds for the entire type, restricted to elements up to a given size,
while assuming that said property holds for the restriction of the type for elements strictly smaller than that size.

This is the final part of the main problem this paper addresses. We want a model of a type theory that:
\begin{itemize}
  \item Allows introspection on types
  \item Is modular and extensible in its type constructors
  \item Allows several multi-argument operations and properties to be defined using mutual induction and recursion
\end{itemize}

More succinctly, the question is, how can we inductively show that the universe defined by some description is an algebra for some signature?

\subsection{Contribution: Expanding Universes \ala Tarski}

This paper answers the aforementioned question, at varying levels of abstraction, using well-founded induction
on constructive ordinals.

\begin{itemize}
  \item We develop a notion of size for the type defined by a datatype description, using
        Strictly Monotone Brouwer Trees~\citep{eremondiStrictlyMonotoneBrouwer2024}.
  \item Using well-founded induction in sizes, we give sufficient criteria for when some signature (operationalized as a presheaf $P$)
        can derive $P(U)$ from $P(X) => P(F(X))$ , where $U$ is the fixed-point of the universe functor $F$.
        Namely, the presheaf must be \textit{mergeable:} if, for some size $s$, we have $P$ for all restrictions of $U$ to sizes $s' < s$,
        we should be able to construct an instance of $P$ for the restriction of $U$ to elements strictly smaller than $s$.
  \item We show a broad class of algebraic structures which fulfill the required functorality and mergeability criteria.
  \item We give an example, using our framework to make an extensible model of a type theory with exceptions.
\end{itemize}

\section{Sized Categories and Mergeable Signatures}

In this section, we take a step back from our goal of type theory in type theory,
and look at a general categorical technique for constructively using induction for showing that an entire
type supports some interface or satisfies some predicate, where the operations/properties
of that predicate involve multiple arguments.

Before diving into the abstract categorical presentation, let us examine the setting
which motivates this chapter.
Suppose we have some type $U : Type$, which is a fixed-point of some functor $F = F_1 + F_2 \ldots F_n : Type -> Type$.
That is, we have an isomorphism $U \cong F\ U$, so we can think of $U$ as an inductive type,
where the $X$ in $F\ X$ denotes self reference.
We imagine each $F_i$ as describing a ``component'' of the type, e.g. a constructor.
For our recurring example (\cref{subsec:exampleUni}), each $F_i$ would be a type former of the object theory.

If all we wanted to show was $\forall (u : U) \ldotp P\ u$ for some predicate $P$, we could do
this by induction. But this does not work for general functors $S$. What if, for example,
we want to show that $U$ is a semilattice, with a transitive partial order and a meet operation?
What if for some components, proving the meet is a greatest lower bound for $F_i\ X$
relies on transitivity of precision on $X$?

\je{TODO better bridge}
Consider some signature $S : \Type -> \Type$. What does an extensible proof of $S\ U$ look like?
We want to be able to reason about $U$ by its components, assuming that the recursive
references satisfy $S$ but assuming nothing else.
That is, we want a way to transform
$(\forall i \ X \ldotp S\ X -> S\ (F_i)\ X) $ into $S\ U$.
Provided that $S$ is functoral, this is equivalent to
$(\forall x \ldotp S \ X -> S\ (F\ X)) -> S\ (F\ U)$.

To construct $S\ U$ from the component-wise proofs, we assume there is
some well-behaved poset $Size$
of sizes for elements $U$, with a function $size : U -> Size$, measuring the depth
of recursive references, as well as a maximum size $bound$
such that $\forall (u : U) \ldotp size\ u < bound$.
We write $U_{\le z}$ as an abbreviation for $\Sigma(u : U)(size\ u \le z)$, and similarly for
$U_{< z}$.
Then for any $z : Size$, the type, we should have $U_{\le z} \cong F\ U_{< z}$. That is, the
type of trees at most $z$ deep is the same as the type of trees whose immediate subtrees
have depth strictly smaller than $z$.

If $Size$ has a well-founded $<$ relation, then to construct $S\ U_{\le z}$,
we can assume $S\ U_{\le z'}$ for all $z' < z$.
From this, we build $S\ U_{< z}$. Our component-wise proof then gives us $S\ (F\ U_{< z})$,
which is isomorphic to $S\ (U_{\le z})$.
By using $bound$ for $z$, we then obtain $S\ U$.

The key ingredient to make such a construction work is a \textit{merging} operation:
whatever $S$ is, we must be able to take instances $S\ U_{\le z'}$ for every $z' < z$, and
somehow flatten those into a single instance that works for the whole type $U$, but restricted
to elements strictly smaller than $z$. Going back to our semilattice example,
to construct the meet operation for $x,y \in U_{< z}$,
we can take their meet in $U_{\le \max(size\ x,size\ y)}$
and weaken the result into $U_{< z}$, since $\max(size\ x, size\ y) < z$.

In fact, we are able to replace $\Type$ with any category $\MCC$, provided that
it can be sized in a way similar to what we described above.
The result of this section were originally proved for the inductive-recursive
types given by descriptions (as we develop in \cref{sec:sized}).
However, we realized after completing the proof that no aspects of the proof relied
on the specifics of descriptions, or even universes \ala Tarski, once the sizing was established.

The result of this section are all mechanized using the agda-categories library~\citep{huFormalizingCategoryTheory2021}
and Agda 2.9.0. Moreover, the result of this section are axiomatically neutral:
they compile with Agda's \texttt{--cubical-compatible} mode, so they do not rely on any
HoTT specific features (univalence/function extensionality), nor do they use Axiom K.

\subsection{Size Poset and Base Category}

Fix some well-founded partial order $(Size, \le)$, with a least-upper-bound $\max$ and a successor operation $\u$,
 where $z \le \u z$ and $z_1 \le z_2 \iff \u z_1 \le \u z_2$.
 Define $x < y := \u x \le y$.
 Let $Size_{\ge z}$ be the partial order of sizes at least as large as $z$, with
 a forgetful functor $forget_{\ge z} : Size_{\ge z} => Size$.
 Let $Size_{< z}$ and $forget_{<z}$ be defined similarly, for the partial order of sizes strictly
 less than $z$.

 Fix a category $\MCC$, and an endofunctor $F_{Cntr} : \MCC => \MCC$.
 Here $Cntr$ denotes ``container'', with the intuition being that this is the functor whose
 fixed point defines some inductive type/structure.
 
\subsection{Sized Fixed Points}

\begin{definition}[Sizing]
  Consider a functor $F_{<} : Size => \MCC$, and define $F_{\le}\ X := F_{<} (\u X)$. Then we say $F_{<}$ is a \textit{sizing} for $\F_{Cntr}$ if there exists $bound : Size$
  such that:

  \begin{itemize}
    \item There is a natural transformation $F_{size} : F_{\le} => F_{Cntr} \o F_{<} $
    \item There is $bound : Size$ such that for each
          $F_{<}\ z \cong F_{Cntr}(F_{<}\ z)$, and the choice of these isomorphisms is natural. \je{TODO phrasing}
    \item For each $z \ge bound$, $F_{<}\ (bound \le z)$ has an inverse, and these inverses
          are natural. \je{TODO phrasing}
  \end{itemize}
\end{definition}
 Here, $F_{\le}\ bound$ serves in place of $U$ from our example above: it is the ``whole'' type,
 where $F_{<}$ and $F_{\le}$, when given a size $z$, produce analogs of $U_{< z}$ and $U_{\le z}$.
 The first condition relates the sizing to the inductive structure: for any size $z$, if we are restricted to size $z$, then we can recover a sub-tree whose immediate subchildren are all strictly smaller than size $z$. 
 The second condition says that the restricting to a size larger than the upper bound still produces a fixed point, in a way that respects restriction.
 The last condition says that $bound$ really is a strict upper bound: allowing elements larger than the bound creates an isomorphic object, and restricting back to $bound$
 is the inverse of this.
 
 Note that $F_{size}$ need not have an inverse. Consider $\MCC$ as $\CatSet$ with
 the $U$ example above, and assume a lowest size $0$ where $0 < size\ u$ for all $u$.
 Then $F_{Cntr}\ U_{< 0}$ contains all trees that are leaves, but $U_{\le 0}$ is empty.
 \je{TODO: FCntr everywhere}

 From these, we can derive some useful properties:
 \je{TODO useful properties.}
 
\subsection{Mergeable Presheaves}

Next, we look at what properties or signatures we can instantiate inductively for
$F_{\le}\ bound$, using the process we described informally above.

First, we require that whatever signature we have be a presheaf $S : \MCC^{\op} => \CatSet$.
That means that whenever we have an instance $S\ A$, and an arrow $B -> A$, we have an instance
$S\ B$.

Second, we need the proof components, e.g. the proof $S\ X$ implies $S\ (F_{Cntr}\ S)$.
We realize this as a natural transformation $\eta_{Parts} : S => S \o F_{Cntr}^{\op}$.
The components give, for any $X \in \MCC$, a mapping $S\ X -> S\ (F_{Cntr}\ X)$,
and the naturality says that this is defined parametrically in $X$, without inspecting its
structure in any discontinuous way.

Finally, we have the merging criteria.

\begin{definition}[Mergeable Presheaf]
We say that a presheaf $S$ is \textit{weakly mergeable} if, for all $z : Size$,
there is a ($\CatSet$) mapping
$merge : \Pi_{z' < z} S\ (F_{\le} z') -> S\ F_{< z}$.
\end{definition}
We will define strong mergeablity in \cref{subsec:strong-merge}, but the weak version is sufficient at this point.

\subsubsection{Extensibility}
Notice that the definition of sizing does not depend at all on the presheaf $S$.
Likewise, the definition of mergeability refers to neither $\eta_{Parts}$ nor
$F_{Cntr}$.
Suppose we have modelled codes for types in a theory as an object in $\MCC$,
and have constructed $F_{<}$ not to depend on any specifics of $F_{Cntr}$.
If we wish to add a type former, we only need to update the definition of $F_{Cntr}$,
the associated inverse/isomorphisms, and the local instance $\eta_{Parts}$.
The proof of mergeability will still apply.

\subsection{Instantiating the Signature}
We will construct a member of $S\ (F_{\le}\ bound)$ by well founded induction on sizes.
First, we form the following arrow in $\CatSet$:

\[\begin{tikzcd}
	{\Pi_{z' < z} S\ (F_{\le}z')} & {S\ (F_{<}z)} && {S\ (F_{Cntr}\ (F_{<}z))} && {S\ (F_{\le} z)}
	\arrow["merge", from=1-1, to=1-2]
	\arrow["{\eta_{Parts}(F_{<}z)}", from=1-2, to=1-4]
	\arrow["{S\ (\eta_{size}(z))}", from=1-4, to=1-6]
\end{tikzcd}\]

The domain of this arrow is exactly the type of the inductive hypothesis for well-founded induction
on $Size$, using the predicate $\forall (z : Size) -> S\ (F_{\le}z)$.
So an instance $S\ F_{\le} bound$ exists.

\begin{theorem}
  \label{thm:inst-ex}
  Consider a sizing $F_{<} : Size => \MCC$ with bound $bound$, a presheaf $S : \MCC^\op => \CatSet$, and natural transformation  $\eta_{Parts} : S => S \o F_{Cntr}^{\op}$.
  If $S$ is weakly mergeable with respect to $F_{<}$, then an element of $S\ (F_{<}bound)$ exists constructively.
\end{theorem}

\subsection{Fixed Point Properties}
\label{subsec:strong-merge}

We have produced an instance, but is it the right one? Informally, we want to show that
the result we get is the same as we would have if we had general recursion and had fed
$\eta_{Parts}$ to itself to build an instance of $S\ F_{\le}bound$.
Likewise, we want the sizes to ``disappear'': beyond constructing the instance,
it should not be necessary to know about sizes to reason about the resulting instance.

However, we need more than the $merge$ mapping in order to show this property,
since there may be such mappings which discard their input and construct nonsense output.
We need some technical machinery in order to express this precisely.

First we note that, since $\CatSet$ has all limits, for each $z$, the functor $S \o (F_{\le} \o forget_{<z})^\op : Sizes_{<z}^\op => \CatSet $
has a limit. Moreover, if we take the limits for all $z : Size$, they form a presheaf $P_{Lim} : Size^\op => \CatSet$.
This functor takes in a size $z$, and produces the set $L$ which (1) has mappings  $L -> S\ F_{\le z'}$ for each $z' < z$,
which are natural with respect to weakenings: if $z_1 \le z_2 < z$, then $P_{Lim}(z)(z_1) = S (F_{\le} (z_1\le z_2))\ (P_{Lim}(z)(z_2))$.
That is, an element of $L$ contains the information of $S$ instances for all sizes up to (but not including) $z$,
but which agree on their smaller elements: restricting the instance for $z_2$ gives the instance for $z_1$. In other words, for each size,
it contains just the information that was missing from the instances for smaller sizes.
There is a forgetful arrow $forgetLim : \lim(S \o (F_{\le} \o forget_{<z})^\op) -> \Pi_{z' < z}(S\ (F_{\le z'})) $,
which simply forgets that the collection of instances respects resctriction.
\je{TODO check notation}

The instances $S\ (F_{< z})$ for a size $Z$ are cones over $S \o (F_{\le} \o forget_{<z})^\op$, \je{TODO explain/prove}
so there is always a mapping $S\ (F_{<} z) -> P_{Lim}(z)$. \je{TODO brackets}
What we want is an inverse to this arrow that factors through $merge$.
In words, if we give $merge$ a collection of instances $S\ (F_{\le} z')$ for all $z' < z$,
and given any $z_1 \le z_2 < z$, the restriction of the $z_2$ instance is precisely the $z_1$ instance,
then the result of $merge$ on that collection should produce an instance of $S\ (F_{< z})$ which,
when we restrict it to $S\ F_{\le z'}$ for $z' < z$, returns whatever $S\ (F_{\le z})$ instance we
originally fed into the merge. Moreover, this should be natural with respect to restriction:
merging a collection and then restricting to a smaller size should be the same as restricting our collection
to a smaller size then merging.

We formalize this requirement as the notion of strong mergeability:

\begin{definition}
  We say that a presheaf $S$ is \textit{strongly mergeable} if it is weakly mergeable via $merge$:
  \begin{itemize}
   \item There is a natural transformation $\eta_{merge} : P_{Lim} => S \o F_{<}^\op $;
    \item For each size $z$, the component $\eta_{merge}(z) = merge \o forgetLim $;
    \item For any $z_1 \le z_2$, we have $F_{<}(z_1\le z_2) \o merge = \pi_{s_1} $.
  \end{itemize}
\end{definition}

The proof is omitted for space, but strong mergeability is enough to let us prove that
the sizes are irrelevant in constructing our instance for $F_{<}bound$:
\je{TODO give intuition}

\begin{theorem}
  Let $I \in S\ (F_{\le}bound)$ be the instance constructed by \cref{thm:inst-ex}.
  Then $I = S(\iota)(F_{Parts}I)$, where $\iota : F_{\le}bound \cong F_{Cntr}(F_{\le}bound)$.
\end{theorem}

That, is $F_{Parts}$ was a way to turn $S(X)$ into $S(F_{Cntr}\ X)$.
Applying this one more time to the instance for $S\ (F_{\le} bound)$ produces what we
started with,
modulo the isomorphism between $F_{\le}bound$ and $F_{Cntr}(F_{\le}bound)$.



\section{Sized Descriptions}
\label{sec:sized}

Having established that way to inductively instantiate a signature for a sizing,
we show that there is at least one useful category and sizing for our goal
of extensibly modelling type theory in type theory.
In this section, we review
\textit{generic descriptions} as a presentation of inductive-recursive datatypes,
then show a subset of those descriptions for which the described type
can be assigned a size.

\subsection{Review: Inductive-Recursive Descriptions}

In this section, we review descriptions as encodings of inductive-recursive datatypes.

We begin with a datatype for descriptions of inductive-recursive types,
as specified by \citep{dybjerFiniteAxiomatizationInductiverecursive1999}.
The Agda implementation is directly based off the work of \citep{ghaniVariationsInductiveRecursiveDefinitions2017},
with some extra work to make it more universe polymorphic, and restricted to
recursive functions that produce types.

\begin{agdacode}
  data IRDesc l {li} (D : Type li)
       : Type  (li ⊔ (lsuc l)) where
   ι : D →  IRDesc l D
   σ : (A : Type l) → (A → IRDesc l {li} D)
     → IRDesc l D
   δ : (A : Type l) → ((A → D) → IRDesc l {li} D)
     → IRDesc l D
 \end{agdacode}

 The type parameter \agda{D} denotes the return type of the recursive function processing the defined datatype.
 There are three constructors:
 \begin{itemize}
   \item An endmarker \agda{ι}, which takes no further data but specifies the value of type \agda{D} to return in the base cases
   \item A sum \agda{σ} which, specifies an index type \agda{A},
         and a mapping from \agda{A} to descriptions,
         and glues them together as a sum along \agda{A}.
         Typically, definitions will start with \agda{σ A ...} where \agda{A} is some finite type of constructor names.
         This constructor is also used to specify non-recursive fields of constructors.

   \item A recursive reference \agda{δ} which specifies a domain type \agda{A} and another description, parameterized by
         a value of the recursive return \agda{D}, which is itself parameterized by a value of the domain \agda{A}.

 \end{itemize}

 Given an element of type \agda{IRDesc}, we can construct both a paramterized datatype (functor), and a recursive function processing that datatype.
 Both are parameterized by a ``self'' type parameter \agda{X}, and a function \agda{X → D}.

 \begin{agdacode}
   ⟦_⟧₀ : ∀ {l li} {D : Type li} → IRDesc l D
     → (X : Type l)(T : X → D) → Type l
⟦ ι e ⟧₀ X T = ⊤
⟦ σ A f ⟧₀ X T = Σ[ a ∈ A ] ⟦ f a ⟧₀ X T
⟦ δ A F ⟧₀ X T = Σ[ g ∈ (A → X) ] ⟦ F (T ∘ g) ⟧₀ X T


⟦_⟧₁ : ∀ {l} {li} {D : Type li} → (c : IRDesc l {li} D)
  → (X : Type l) → (T : X → D) → ⟦ c ⟧₀ X T → D
⟦ ι e ⟧₁ X T _ = e
⟦ σ A f ⟧₁ X T (a , x) = ⟦ f a ⟧₁ X T x
⟦ δ A F ⟧₁ X  T (g , x) = ⟦ F (T ∘ g) ⟧₁ X T x
\end{agdacode}

For the interpretation type \agda{⟦_⟧₀}:
\begin{itemize}
  \item The type for \agda{ι} takes no data;
  \item The type for \agda{σ A f} takes an \agda{A} value, and a value of the ``tail'' description's type, instantiated with the \agda{A} value;
  \item The type for \agda{δ A F} takes a function from \agda{A} to the parameter type \agda{X}, followed by a value of the ``tail'' description's
        instantiated type. (When we take the fixed point, this type X will be replaced by the datatype itself.)
\end{itemize}

For the interpretation function \agda{⟦_⟧₁}:
\begin{itemize}
  \item For \agda{ι}, the function returns whatever value was attached;
        For \agda{σ}, the input contains a value \agda{a : A} and a value \agda{x} of the ``tail'' datatype, which are used as the arguments to recursively
        compute the value for \agda{x}. The case for \agda{δ} work similarly, except instead of \agda{a : A} we have \agda{g : A -> X},
        e.g. A-indexed occurences of the recursive type \agda{X}.
\end{itemize}
We refer the reader to \citep{chapmanGentleArtLevitation2010,mcbrideOrnamentalAlgebrasAlgebraic2011} for comprehensive descriptions of how to specify datatypes using descriptions.

\subsubsection{Example: Universe}
To see \agda{IRDesc} in action, consider the inductive-recursive universe from \cref{subsec:exampleUni}.
This can be encoded as the following description:

\begin{agdacode}
data UCtor : Type where
  UNIT NAT PI VEC : UCtor


UnitDesc NatDesc PiDesc VecDesc UniDesc
  : IRDesc lzero Type

UnitDesc = ι ⊤
NatDesc = ι ℕ
PiDesc = δ ⊤ (λ dom → δ (dom tt) λ cod
               → ι ((x : dom tt) → cod x))
VecDesc = δ ⊤ (λ X → σ ℕ (λ n → ι (Vec (X tt) n)))

UniDesc = σ UCtor
(λ { UNIT → UnitDesc ; NAT → NatDesc
     ; PI → PiDesc ; VEC → VecDesc })
\end{agdacode}

First, we define a type \agda{UCtor} of tags for the different constructors.
Since the universe is the sum of its constructor types, the description begins
with \agda{σ UCtor}, followed by a case for each constructor.

\begin{itemize}
  \item For \agda{UNIT}, there are no fields, the $\El$ should produce the unit type,
        so the description is \agda{ι ⊤ }. \agda{NAT} is similar, but $\El$ produces
        \agda{ℕ}.
  \item In the \agda{PI} case, we have two fields, both of which recursive refer to the universe: the domain, and the codomain, whose type
        depends on the result of $\El$ for the domain.
        The description first uses \agda{δ ⊤} to indicate a field of type \agda{⊤ → X},
        which is equivalent to just having a field of type \agda{X}.
        The remaining description is parameterized by \agda{dom : ⊤ → Type}.
        For the second field, we have \agda{δ (dom tt)}, indicating that the codomain
        field has type \agda{dom tt → X}. For the final description,
        we bind \agda{cod : dom tt → Type} for the codomain $\El$ value.
        Finally, we end wit
        \agda{ι ((x : dom tt) → cod x)},
        indicating that there are no more fields, and that $\El$  should produce
        \agda{((x : dom tt) → cod x)} for a $\Pi$-type.
  \item \agda{VEC} works similarliy to \agda{PI}, but the second field is of type
        \agda{ℕ}, which is not recursive, so we use \agda{σ} instead of \agda{δ}.
        The final \agda{ι} establishes that $\El$ should produce $\mathsf{Vec}\ {A}\ {n}$.
\end{itemize}

        Notice that \agda{UnitDesc}, \agda{PiDesc}, etc. are \textit{not} mutually dependent,
        and could easily be separated into different files. We separately specify what
        each part of the universe looks like, and then glue them together in \agda{UniDesc}.

        Feeding \agda{UniDesc} to \agda{⟦_⟧₀} yields a type equivalent to:

        \begin{agdacode}
λ X T → Σ UCtor
  (λ { UNIT → 𝟙
    ; NAT → 𝟙
    ; PI → Σ[ dom ∈ 𝟙 → X ] Σ[ cod ∈ T (dom tt) → X] 𝟙
    ; VEC → Σ[ A ∈ 𝟙 → X ] Σ[ n ∈ ℕ ] 𝟙
    })
        \end{agdacode}

        (Note that they are not definitionally equal, since the reduction of \agda{UniDesc} is blocked by the pattern match on the \agda{UniCtor} argument, nor propositionally equal, in the absence of postulated function extensionality.)
        A fixed point of this function
        yields a type with the same data as the universe $\bC$ from \cref{sec:intro},
        where \agda{T} serves as $\El$.

        \subsubsection{Fixed Points of Descriptions}

        Each description defines a type parameterized by another type and a decoding function.
        To actually get an inductive datatype and recursive function, we need to take the fixed point.

        \begin{agdacode}
module Fix {l li} {D : Type li} where
    data U (c : IRDesc l D) : Type l
    T : {c : IRDesc l D} →  U c → D
    ⟦_⟧'₁ : ∀ {c} → (c' : IRDesc l D)
      → ⟦ c' ⟧₀ (U c) T  → D

    data U c where
        intro : ⟦ c ⟧₀ (U c) T → U c

    T {c = c} (intro x) = ⟦ c ⟧'₁ x

    -- Helps Agda see that this is terminating
    ⟦ ι e ⟧'₁ _ = e
    ⟦ σ A f ⟧'₁ (a , x) = ⟦ f a ⟧'₁ x
    ⟦ δ A F ⟧'₁ (g , x) = ⟦ F (λ x → T (g x)) ⟧'₁ x
        \end{agdacode}

        That is, for any description \agda{D}, the datatype \agda{U D}
        takes the functor and function that \agda{⟦_⟧₀} and
        \agda{⟦_⟧₁}
        generate from \agda{D}, and feed them to themselves, getting the fixed point.
        The self-reference is behind the \agda{intro} constructor, so the resulting type
        is only a fixed-point up to isomorphism.

       Returning to our example, \agda{U UniDesc} contains the same data as
         $\mathbb{C}$, since the argument to \agda{intro} has type equivalent to:

        \begin{agdacode}
Σ UCtor
 (λ { UNIT → ⊤
    ; NAT → ⊤
    ; PI → Σ[ dom ∈ ⊤ → U UniDesc ]
             Σ[ cod ∈ El (dom tt) → U UniDesc] ⊤
    ; VEC → Σ[ A ∈ ⊤ → U UniDesc ] Σ[ n ∈ ℕ ] ⊤
    })
        \end{agdacode}

         \subsection{SMB-Trees}
         \label{subsec:smbt}
While the various presentations of ordinals are classically equivalent,
in a constructive setting they are not, and can have very different behaviours
and properties.
We choose Strictly Monotone Brouwer Trees (SMBTs), which have the following
key features which are crucial to our argument:

\begin{itemize}
  \item They are parameterized over a Universe \ala Tarski, so that one can take the
        least-upper-bound of infinite sequences, indexed by any type encoded in the universe. By using codes, the type of ordinals
  \item They have a computable binary $\max$ operator which is a true least-upper-bound,
        and is also \textit{strictly monotone:} if $a < b$ and $c < d$,
        then $\max(a,b) < \max(c,d)$.
\end{itemize}

We list some of the important operations on SMBTs. Full definitions can be found in \citep{eremondiStrictlyMonotoneBrouwer2024}.
Note that the introduction forms are not data constructors, and the SMBT library
does not expose a way to pattern match on trees.

\begin{agdacode}
  Size : Type
  _≤_ : Size → Type

  Z : Size
  ↑_ : Size → Size
  Lim : (c : SzCode) → (SzEl c → Size) → Size

  ≤-Z : ∀ s → Z ≤ s
  ≤-sucMono : ∀ s t → s ≤ t → ↑ s ≤ ↑ t
  ≤-limUpperBound : ∀ {c} (f : SizeEl c → Size) k
    → f k ≤ Lim c f
  ≤-limLeast : ∀ {c} (f : SizeEl c → Size) s
    → (∀ k → f k ≤ s ) → Lim c f ≤ s

  _<_  = λ s t → ↑ s ≤ t
  max : Size → Size → Size
  max-≤L : ∀ s t → s ≤ max s t
  max-≤R : ∀ s t → t ≤ max s t
  max-Least : ∀ r s t → s ≤ r → t ≤ r → max s t ≤ r
  max-strictMono : ∀ q r s t → q < s → r < t
  → max q r < max s t

  sizeInd : ∀ {ℓ} (P : Type ℓ)
    → (∀ s → (∀ s' → s' < s → P s') → P s)
    → ∀ {s} ­→ P s
        \end{agdacode}

        \subsection{Choosing a Size Code}

        For the remainder of this section \je{paper?}
        we assume we have some description \agda{UniDesc},
        which is the description of the Tarski universe about which we want to prove something.
        We will write \agda{Code = U UniDesc} and \agda{El = T UniDesc : Uni → Type}
        for the fixed-point inductive type and function given by the description.
        \je{TODO check names}

        Given such a description, we make the following universe of codes for sizes:

        \begin{agdacode}
  data SzCode : Type where
    nat : SzCode
    fin : ℕ → SzCode
    code : Code → SzCode
    reflect : SzCode

  SzEl : SzCode → Type
  SzEl nat = ℕ
  SzEl (fin n) = (Fin n)
  SzEl (code c) = El c
  SzEl reflect = Code
        \end{agdacode}

        This allows us to take limits over the elements of any code,
        finite and Nat-indexed sequences,
        but also over all codes, which will eventually let us take the maximum
        of the size of all codes without raising the universe level of codes.

        For clarity, when we write \agda{Lim c f}, we will mean
        \agda{Lim (code c) f}, as this is the most common case.
        In the accompaniying Agda code, this notation is enabled through
        Agda's module and import system.

        \subsection{Which Descriptions Allow Sizing?}
        With SMBTs, since we allow for limits over a limited set of index types,
        not every possible description yields admits a straightforward mapping
        from its type to sizes.
        \je{TODO clarify terminology: description, its type, its function. vs universe, codes, and elements}
        We define a predicate relative to our top-level \agda{UniDesc}
        of descriptions which only contain types that can be mapped to codes.
        \je{TODo remove polymorphism when need}
        \je{TODO rename all SizeEl to SzEl}

        \begin{agdacode}
data IsSized :  IRDesc ℓ D →  Type _ where
  ιsized : ∀ {x} → IsSized (ι x)
  σsized : ∀ {A d} → (∀ i → IsSized (d i))
    → IsSized (σ A d)
  δℂsized : ∀ {A d}
    → (Σ[ c ∈ SzCode ](TyEmbed A (SizeEl c)))
    → (∀ f →  IsSized (d (T {c = desc} ∘ f)))
    → IsSized (δ A d)
        \end{agdacode}

        The description \agda{ι} can always be sized, and a \agda{σ} description can be sized if its tail can be. We use sizes as ordinals to model the depth of the trees described by a description, so the non-recursive arguments are not taken into account.
        For \agda{δ},
        we allow as a domain any type that embeds into the decoding of some code \agda{c : Uni}.
        This is flexible enough to allow for using $\bOne$ as the domain when representing
        first-order inductive uses, while also accommodating representations of $\Pi$-types
        and other dependent types.


\je{TODO}
        
\begin{agdacode}
TODO
\end{agdacode}

        \subsection{Assigning Sizes to Trees}

        As one might guess from the name, the \agda{IsSized} predicate
        carves out a subset of descriptions for which each element
        can be assigned a size, using the instantiations of SMBTs from \cref{subsec:smbt}.
        
        \begin{agdacode}
calcSize : ∀{d} → IsSized d → ⟦_⟧₀  d (U desc) T → Size
size :   U desc → Size

calcSize ιsized x =  Z
calcSize (σsized sized) (i , rest)
  = calcSize (sized i) rest
calcSize (δ⊤sized restSize) (f , rest)
  = max (size (f tt)) (calcSize (restSize (f tt)) rest)
calcSize (δℂsized (c , embA) restSize) (f , rest)
  = max (Lim c (size ∘ f ∘ embA .from))
        (calcSize (restSize f) rest)

size (intro x) = ↑ (calcSize descSized x)

\end{agdacode}

        Sizes measure the depth of recursive references in a tree.
        An \agda{ι} tree has size 0, and the size of a \agda{σ} element is calculated by ignoring
        the non-recursive field. For recursive fields, we take the maximum of the size of
        the first field and the (recursive) size of the remaining fields:
        the size of the function \agda{f} is the limit of \agda{size} called on every possible output of \agda{f}. The embedding
        \agda{embA} has a \agda{.from} field which provides a conversion from the actual domain
        type to some size code that we can take a limit over.
        \je{TODO .from}

        \subsection{Constructing A Sizing}

        Having assigned a size to each element of a sizeable description's type,
        we define a category of universes, show that each description corresponds
        to an object in this category, and construct a corresponding sizing.
        
        For this section, we assume function extensionality, which is necessary
        to generically establish the functorality of \agda{⟦_⟧₀}.
        We conjecture that this can be avoided using Setoids, and by using a predicate similar
        to \agda{IsSized} to carve out the subset of descriptions that provably
        respect extensionally equal functions, but we leave this to future work.
        Alternatively, one can prove functorality for \agda{⟦_⟧₀} instantiated to a specific description.

        \subsubsection{The Category of Universes}

        We first define a category $\MCU$ of universes \ala Tarski:

        \begin{definition}
          We define $\MCU$ to be the category where:
          \begin{itemize}
            \item Objects are pairs $(\bC , \El)$ where $\bC : \Type$ and $\El : \bC -> \Type$
            \item An arrow $(U, \El_U)->(V,\El_V)$ is a cartesian morphisms: a function $f : U -> V$ such that $\forall (u : U), \El_U\ u = \El_V\ (f\ u)$ .
          \end{itemize}
        \end{definition}
        That is, arrows between universes \ala Tarski are functions between code types which preserve $\El$ for their image.
        This definition is a specialization of the category of indexed families given in \citep{ghaniVariationsInductiveRecursiveDefinitions2017}.
        \je{TODO type vs set}
        In the Agda implementation, these universes are parameterized by a level $\ell$,
        but we omit such annotations for readability.

        If we look at the interpretation of a description $d$ (before taking its fixed point),
        it is clear that it can be viewed as a mapping from $\MCU$ to itself, since both
        $\llbracket\_\rrbracket_0$ and $\llbracket\_\rrbracket_0$ take a code
        and an interpretation as input, and whose results together
        form a code-interpretation pair.
        With the assumption of extensionality, this mapping is functoral:
        
        \begin{theorem}
          For a desciption $d$, the pair $(\llbracket d \rrbracket_0, \llbracket d \rrbracket_1)$ defines a functor $\llbracket d\rrbracket : \MCU => \MCU$.
          Moreover, $\mu d \cong \llbracket d \rrbracket \mu d$ in $\MCU$.
        \end{theorem}

        \subsubsection{Restricting by Size}

        For a fixed description $d$ for which there exists an \agda{IsSized} proof $d_{size}$,
        we can define a functor $F_{<} : Size => \MCU $ by $F_{<}(z) = (\Sigma(u : \mu d)\ldotp size\ u < z, \El_{\mu d} \o \pi_1) $.
        The action on morphisms leaves $u$ unchanged, and uses the property that if $z < z_1$ and $z_1 \le z_2$ then $z < z_2$. 
        \je{TODO make sure we show this property}.
        We can similarly define $F_{\le}(z) = (\Sigma(u : \mu d)\ldotp size\ u \le z, \El_{\mu d} \o \pi_1)$, which is equivalent to $F_{<}(\u z)$.
        Our choice of size codes in \cref{subsec:smbt} means there exists $bound : Size$ such that
        $\forall (u : \mu d), size\ u < bound$. It is then trivial to show that
        $\mu d \cong F_{<} bound \cong F_{\le} bound$,
        and satisfy all the required naturality properties,
        since they leave the first element $u : \mu d$ unchanged and merely update the
        proof that $size\ u$ is properly bounded.
        We assume such proofs are irrelevant: in the Agda implementation this is
        achieved using setoids, a strategy which works well with the Agda-categories library~\citep{huFormalizingCategoryTheory2021}.

        The least trivial part of a sizing to prove is $F_{size}$, which establishes converts
        between a tree whose size is bounded and a tree whose subtrees are all of bounded size.
        In this case, we have to proceed by induction on the structure of $d$, but so long as we
        have a $d_{size}$ proof, the instance can be provided in each case.
        In particular, the case for $\delta$ relies on the fact that limit sizes are upper bounds
        and that for higher-order recursive occurences $A -> \mu d$, any $a : A$ is equal to
        $e^{-1}(e\ a)$ for some embedding $e : A -> B$, where we can take limits over $B$ in $Size$.


\section{Discussion}

\subsection{Related Work}

This work is part of a long line of research attempting to model type theory in type theory.
As stated in our introduction,
past efforts have used generic programming~\citep{mcbrideOutrageousMeaningfulCoincidences2010}, quotient inductive types~\citep{kaposiTypeTheoryType},
mechanized logical relations~\citep{abelDecidabilityConversionType2017}, and axiomatic models of set theory~\citep{sozeauCoqCoqCorrect2019}.
Efforts have also been made towards self-verification for theorem provers, such as in Rocq/Coq~\citep{sozeauCoqCoqCorrect2019a} and Lean~\citep{LeanproverConleche2026}.
To our knowledge, our approach is the first which is focused on extensible modelling of type theory in type theory,
without resorting to domain theory or other approaches that limit introspection.

The problem of constructing a fixed point over an infinite chain of ordinals
is closely related to Adamek's fixed point theorem~\citep{pohlovaSumsGeneralizedAlgebraic1973,adamekFreeAlgebrasAutomata1974},
which allows for the construction of initial algebras for functors in categories with ordinal-indexed limits.
However, the use of classical ordinals makes this theorem ill-suited to constructive math and proof assistants.
Various approaches have been proposed for constructing initial algebras constructively,
such as with recursive coalgebras~\citep{adamekInitialAlgebrasIteration2021,wissmannInitialAlgebrasUnchained2024}
and inflationary iteration~\citep{pittsConstructingInitialAlgebras2022}.
Our problem is slightly different: we already have the initial algebra for a datatype (from the inductive-recursive description),
and we want to iteratively construct an instance of a presheaf for that type.
Determining whether our problem could be solved by Adamek's theorem or a similar technique is left to future work.
Moreover, while some categorical tools are used in our proofs, the proof obligations that one has for using our technique
are fairly light in category theory, and should be more accessible to a broad audience of type theory researchers.

\subsection{Conclusion}

Our work provides a generic interface for constructing a type theory in type theory and proving
algebraic properties about those types. We allow for a separation of the construction of a proof for each type former,
and the inductive gluing together of those proofs into one about the entire type. Moreover, the result is provably equal
to what one would obtain using (unsafe) general recursion. Finally, we show a large class of descriptions
of inductive-recursive types which can be sized and used with the given proof technique, allowing for a straightforward
construction of type formers.
Our results are mechanized in Agda.
It is our hope that this work lays a foundation for libraries of results about type theory,
and will enable exploration of what sorts of structures can be proved to be strongly mergeable.

It is worth mentioning that this work began as an attempt to model a specific type theory
in type theory, and was gradually abstracted and generalized using category theory as patterns were noticed.
We anticipate that seasoned category theorists reading this work may notice further opportunities for generalization
or more straightforward ways to obtain the desired properties.

\bibliography{zoteroRefs}

\end{document}